\documentclass[aps,prl,twocolumn,superscriptaddress,floatfix]{revtex4}%
\usepackage{graphicx}
\usepackage{dcolumn}
\usepackage{bm}
\usepackage{hyperref}
\usepackage{amssymb}
\usepackage{amsmath}
\usepackage{amsfonts}
\usepackage{amssymb}
\usepackage{color}%
\usepackage{float}
\begin{document}
\title{Continuous loading of 1080 $^{171}\mathrm{Yb}$ tweezer arrays in dual-wavelength magic-angle optical tweezers}
\author{Yang-Guang He}
\thanks{These authors contributed equally to this work.}
\affiliation{Hefei National Research Center for Physical Sciences at the Microscale and School of Physical Sciences, University of Science and Technology of China, Hefei 230026, China}
\affiliation{Hefei National Laboratory, University of Science and Technology of China, Hefei 230088, China}
\author{Huan Yang}
\thanks{These authors contributed equally to this work.}
\affiliation{Hefei National Research Center for Physical Sciences at the Microscale and School of Physical Sciences, University of Science and Technology of China, Hefei 230026, China}
\affiliation{Hefei National Laboratory, University of Science and Technology of China, Hefei 230088, China}
\author{Xiao-Quan Zhang}
\affiliation{Hefei National Research Center for Physical Sciences at the Microscale and School of Physical Sciences, University of Science and Technology of China, Hefei 230026, China}
\affiliation{Hefei National Laboratory, University of Science and Technology of China, Hefei 230088, China}
\author{Hao-Peng Wang}
\affiliation{Hefei National Research Center for Physical Sciences at the Microscale and School of Physical Sciences, University of Science and Technology of China, Hefei 230026, China}
\affiliation{Hefei National Laboratory, University of Science and Technology of China, Hefei 230088, China}
\author{Shuai-Yu Gong}
\affiliation{Hefei National Research Center for Physical Sciences at the Microscale and School of Physical Sciences, University of Science and Technology of China, Hefei 230026, China}
\affiliation{Hefei National Laboratory, University of Science and Technology of China, Hefei 230088, China}
\author{Bo-Wei Wang}
\affiliation{Hefei National Research Center for Physical Sciences at the Microscale and School of Physical Sciences, University of Science and Technology of China, Hefei 230026, China}
\affiliation{Hefei National Laboratory, University of Science and Technology of China, Hefei 230088, China}
\author{Wen-Jie Zhang}
\affiliation{Hefei National Research Center for Physical Sciences at the Microscale and School of Physical Sciences, University of Science and Technology of China, Hefei 230026, China}
\affiliation{Hefei National Laboratory, University of Science and Technology of China, Hefei 230088, China}
\author{Bo Zhao}
\affiliation{Hefei National Research Center for Physical Sciences at the Microscale and School of Physical Sciences, University of Science and Technology of China, Hefei 230026, China}
\affiliation{Hefei National Laboratory, University of Science and Technology of China, Hefei 230088, China}
\affiliation{Shanghai Research Center for Quantum Science and CAS Center for Excellence in Quantum Information and Quantum Physics, University of Science and Technology of China, Shanghai 201315, China}
\author{Jian-Wei Pan}
\affiliation{Hefei National Research Center for Physical Sciences at the Microscale and School of Physical Sciences, University of Science and Technology of China, Hefei 230026, China}
\affiliation{Hefei National Laboratory, University of Science and Technology of China, Hefei 230088, China}
\affiliation{Shanghai Research Center for Quantum Science and CAS Center for Excellence in Quantum Information and Quantum Physics, University of Science and Technology of China, Shanghai 201315, China}

\begin{abstract}{Neutral-atom quantum computing requires the construction and maintenance of large-scale, defect-free atomic arrays. $^{171}\mathrm{Yb}$ is a promising candidate for quantum computing, but preparing large-scale tweezer arrays is difficult because of its relatively small optical polarizability and the limited availability of high-power lasers suitable for magic trapping conditions. Here, we demonstrate the continuous loading of a 1080-site $^{171}\mathrm{Yb}$ optical tweezer array with near-unity filling. By employing dual-wavelength optical tweezers, with each wavelength operated at its respective magic angle, we achieve high-fidelity, low-loss fluorescence imaging and gray molasses cooling in both tweezer arrays using the same imaging and cooling light, respectively. This allows us to prepare a 1080-site dual-wavelength magic-angle tweezer array through continuous loading, achieving an average filling fraction of approximately 98.4\%. Our approach can be readily extended to larger arrays by incorporating additional magic-angle tweezer arrays at other wavelengths, thus providing a practical route toward large-scale $^{171}\mathrm{Yb}$ quantum computing platforms.}
\end{abstract}
\maketitle

Neutral-atom arrays in optical tweezers have attracted considerable research interest in recent years because of their potential for realizing quantum computation \cite{saffman2010quantum,kaufman2021quantum,graham2022multi,bluvstein2024logical,bluvstein2026fault}, quantum simulation \cite{labuhn2016tunable,bernien2017probing,semeghini2021probing,scholl2021quantum}, and precision measurements \cite{omran2019generation,young2020half}. In this architecture, individual atoms are trapped in optical tweezers and nearly defect-free tweezer arrays can be assembled from randomly loaded configurations through atom rearrangement \cite{endres2016atom,barredo2016atom,kim2016situ}. Atoms are detected using fluorescence imaging, and Rydberg blockade are used to implement quantum gates \cite{isenhower2010demonstration,wilk2010entanglement,levine2018high,graham2019rydberg,madjarov2020high,fu2022high}.

Among the various atomic species being explored for neutral-atom quantum computing, fermionic alkaline-earth-like $^{171}\mathrm{Yb}$ atoms have attracted particular interest. The nuclear spin of $^{171}\mathrm{Yb}$ ($I=1/2$) has a long coherence time, and thus provides a natural two-level system for qubit encoding. Cooling and imaging can be performed using a narrow-linewidth optical transition \cite{saskin2019narrow}. Moreover, encoding qubits in the metastable clock state enables erasure conversion, which can be used to increase the error threshold for fault-tolerant quantum computation \cite{wu2022erasure}. Motivated by these advantages, considerable experimental efforts have been devoted to developing neutral-atom quantum computing platforms based on $^{171}\mathrm{Yb}$ \cite{jenkins2022ytterbium,lis2023midcircuit,ma2022universal,norcia2023midcircuit,nakamura2024hybrid,muzi2025microsecond}. Notable advances include the demonstration of high-fidelity quantum gates \cite{muniz2025high,senoo2026high}, erasure conversion \cite{ma2023high}, logical qubit encoding \cite{zhang2026logical,reichardt2024fault} and quantum error correction with the toric code \cite{computing2026quantum}.

To implement fault-tolerant quantum computation, large-scale atomic arrays are required to encode logical qubits using multiple physical qubits \cite{pichard2024rearrangement,lin2025ai,manetsch2025tweezer,zhu2026high,engel2026parallel,lim2026defect}. Furthermore, continuous atom replenishment is essential \cite{norcia2024iterative,muniz2025repeated,chiu2025continuous,li2026fast}, as deep quantum circuits involve numerous sequential operations, during which atom loss is inevitable. Achieving these goals imposes two key experimental requirements. First, a large-scale optical tweezer array with deep trapping potentials must be realized, requiring atoms with large optical polarizability and high-power trapping lasers. Second, high-fidelity, low-loss fluorescence imaging must be achieved across the entire array, which requires magic-wavelength trapping conditions for narrow-linewidth imaging.

Although both requirements can be readily met with alkali atoms such as Rb and Cs, satisfying them simultaneously with $^{171}\mathrm{Yb}$ is challenging. High-fidelity narrow-line imaging has been demonstrated in magic-wavelength optical tweezers at 483 nm and 783 nm \cite{ma2022universal,norcia2024iterative}, as well as in magic-angle optical tweezers at 759 nm \cite{lis2023midcircuit}. However, the corresponding optical polarizabilities are only in the range of 180--300 atomic units, which is considerably smaller than the optical polarizability of Rb at 852 nm or Cs at 1064 nm. Consequently, generating large-scale tweezer arrays with deep trapping potentials requires substantial optical power. This presents a significant experimental challenge due to the limited availability of high-power laser sources at these wavelengths. As a result, most experiments involving $^{171}\mathrm{Yb}$ have been limited to arrays containing at most a few hundred atoms.

To date, the only demonstrated approach that has enabled the operation of more than 1000 $^{171}\mathrm{Yb}$ atoms is the one developed by Atom Computing \cite{norcia2024iterative}. This approach combines cavity-enhanced optical lattices and optical tweezer arrays \cite{park2022cavity}. In their experiment, atoms are initially stored in optical tweezers with relatively shallow trapping potentials. When fluorescence imaging is required, the atoms are transferred from the tweezer array into a cavity-enhanced optical lattice operating under magic trapping conditions. The optical cavity enhances the lattice intensity, allowing deep trapping potentials to be achieved with relatively low laser power and thereby facilitating low-loss fluorescence imaging of large $^{171}\mathrm{Yb}$ arrays. Using this approach, continuous loading of an array with up to 1225 $^{171}\mathrm{Yb}$ sites has been demonstrated.

Despite these achievements, this approach has several limitations. First, the maximum size of the atomic array is ultimately constrained by the cavity mode waists (183 and 268 $\mu\mathrm{m}$ in Ref. \cite{norcia2024iterative}), which are substantially smaller than the typical field of view of an imaging objective (500 $\mu\mathrm{m}$--1.5 mm). Second, implementing a cavity-enhanced optical lattice requires a sophisticated experimental design and precise optical alignment, making the overall setup technically demanding. Therefore, a straightforward and scalable approach that enables continuous loading of large $^{171}\mathrm{Yb}$ tweezer arrays without relying on cavity-enhanced optical lattices, remains highly desirable.

In this article, we demonstrate continuous loading of a 1080-site $^{171}\mathrm{Yb}$ tweezer array  in dual-wavelength magic-angle optical
tweezers. We demonstrate high-fidelity, low-loss imaging in magic-angle 759-nm and 783-nm tweezer arrays using the same imaging light. Gray molasses cooling also works well for both arrays using the same cooling light. By combining the two magic-angle optical tweezer arrays, we achieve continuous loading of 1080 $^{171}\mathrm{Yb}$ atoms with an average filling fraction of approximately 98.4\%. Our approach can be readily scaled up by incorporating multiplexed-wavelength tweezer arrays operated at their respective magic angles, thereby providing a scalable and practical route toward large-scale quantum computation with $^{171}\mathrm{Yb}$.

Our experimental setup is shown in Fig. 1. We first prepare a three-dimensional magneto-optical trap (MOT) using the broad 399 nm $^{1}S_{0}\rightarrow {^{1}P}_{1}$ transition with a linewidth of about $2\pi\times$29 MHz. The atoms are loaded from a two-dimensional MOT operating on the same broad transition, with a typical loading time of 100 ms. The atoms are then transferred to a frequency-broadened narrow-linewidth MOT operating on the 556 nm $^{1}S_{0}\rightarrow{^{3}P}_{1}$ transition with a linewidth of about $2\pi\times$182 kHz. The frequency broadening is achieved by sweeping the radio-frequency signal driving an acousto-optic modulator (AOM). We subsequently compress the narrow-linewidth MOT by reducing the frequency-sweep range, lowering the optical power, and decreasing the magnetic-field gradient. The narrow-linewidth MOT stage lasts approximately 80 ms.

\begin{figure}[ptb]
\centering
\includegraphics[width=8cm]{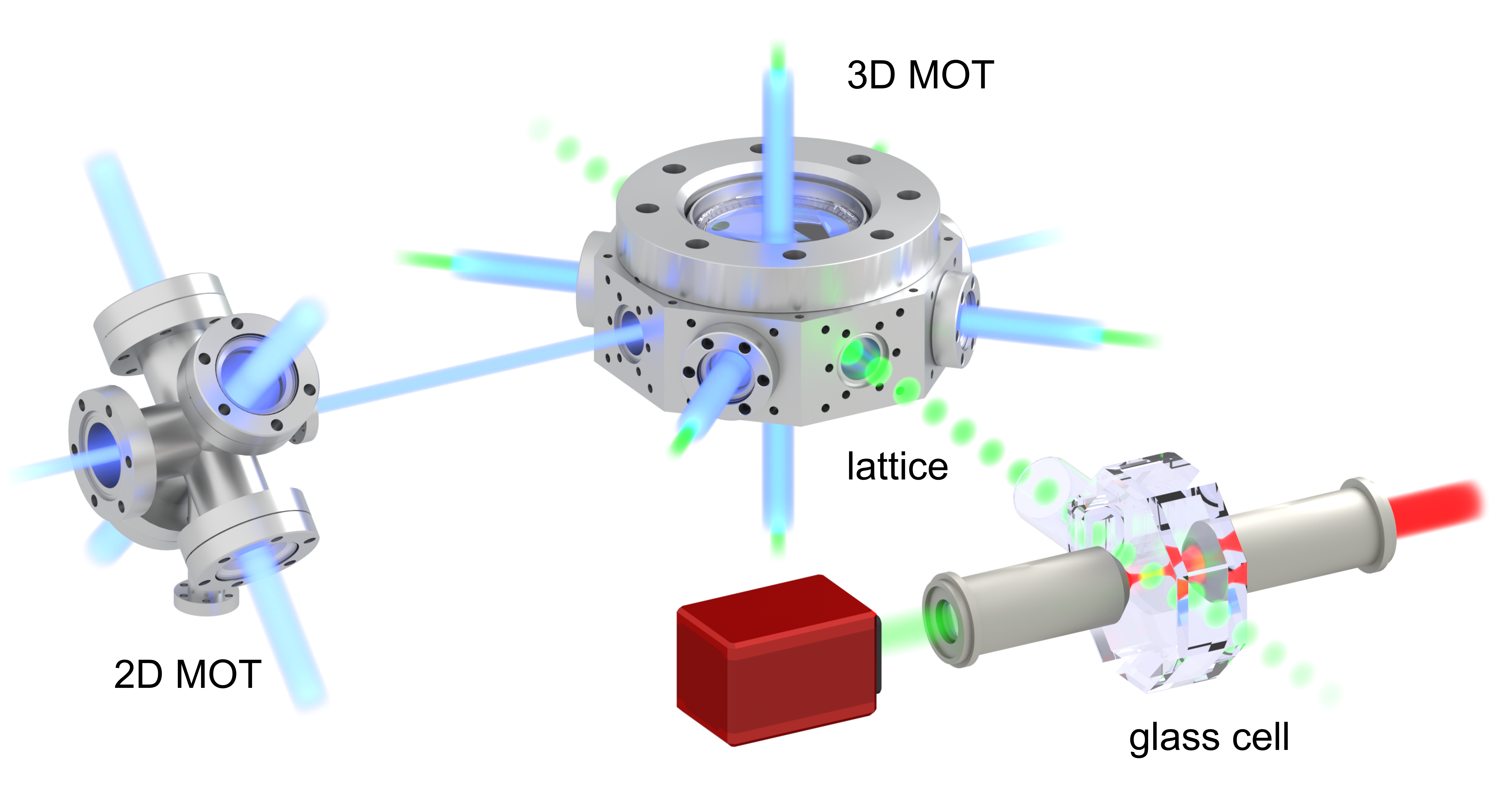}\caption{Illustration of experimental setup. Atoms from a 2D MOT are captured by a broad-linewidth 3D MOT and subsequently transferred to a narrow-linewidth 556-nm MOT. After compression, the atoms are transferred into a transport optical lattice formed by two counter-propagating 556-nm beams. The transport lattice carries the atoms to a glass cell, where they are continuously loaded into a dual-wavelength magic-angle tweezer array. The fluorescence emitted by the atoms in the tweezers is collected and detected using an EMCCD camera. }
\label{fig1}%
\end{figure}

The atoms are subsequently loaded into a transport optical lattice formed by two counterpropagating 556 nm laser beams, red-detuned by approximately 12 GHz from the $^{1}S_{0}\rightarrow {^{3}P}_{1}, F=3/2$ transition. The beam waists of the two lattice beams are separated by approximately 30 cm, with one beam waist located about 5 cm from the center of the 3D MOT. With a laser power of approximately 0.4 W, we obtain a one-dimensional optical lattice with a trap depth of higher than approximately 140 $\mu\mathrm{K}$. After loading the atoms into the optical lattice, we switch off the MOT light and vary the frequency of one of the lattice beams to transport the atoms over a distance of approximately 40 cm to a glass cell. The transport takes approximately 61 ms. Two high-numerical-aperture (NA=0.65, FOV=500 $\mu$m) objectives are installed near the glass cell. One objective is used to generate various optical tweezer arrays, while the other is used for fluorescence imaging.

After the atoms are transported to the glass cell, they are loaded into a movable optical tweezer array operating at 759 nm and generated using a pair of acousto-optic deflectors (AODs). The array consists of $30\times4$ tweezer sites, with a spacing of approximately 4.5 $\mu\mathrm{m}$ between neighboring sites. The total tweezer laser power, measured before the objective, is approximately 780 mW, corresponding to a trap depth of approximately 220 $\mu\mathrm{K}$. To transfer the atoms from the optical lattice into the tweezers, we overlap the tweezer array with the optical lattice for several ms and then switch off the lattice. The movable tweezer array is first moved upward by 157 $\mu$m over 5 ms using a galvo scanner and held at the midpoint of the trajectory. We apply a 20 ms near-resonant 556 nm light pulse to induce light-assisted collisions (LAC), resulting in a maximum occupancy of one atom per tweezer. Subsequently, the tweezer array is moved upward by another 157 $\mu$m over 5 ms using the galvo scanner to reach the reservoir region, and the tweezer power is increased to 4.3 W over 1 ms.

\begin{figure}[htpb]
\centering
\includegraphics[width=8cm]{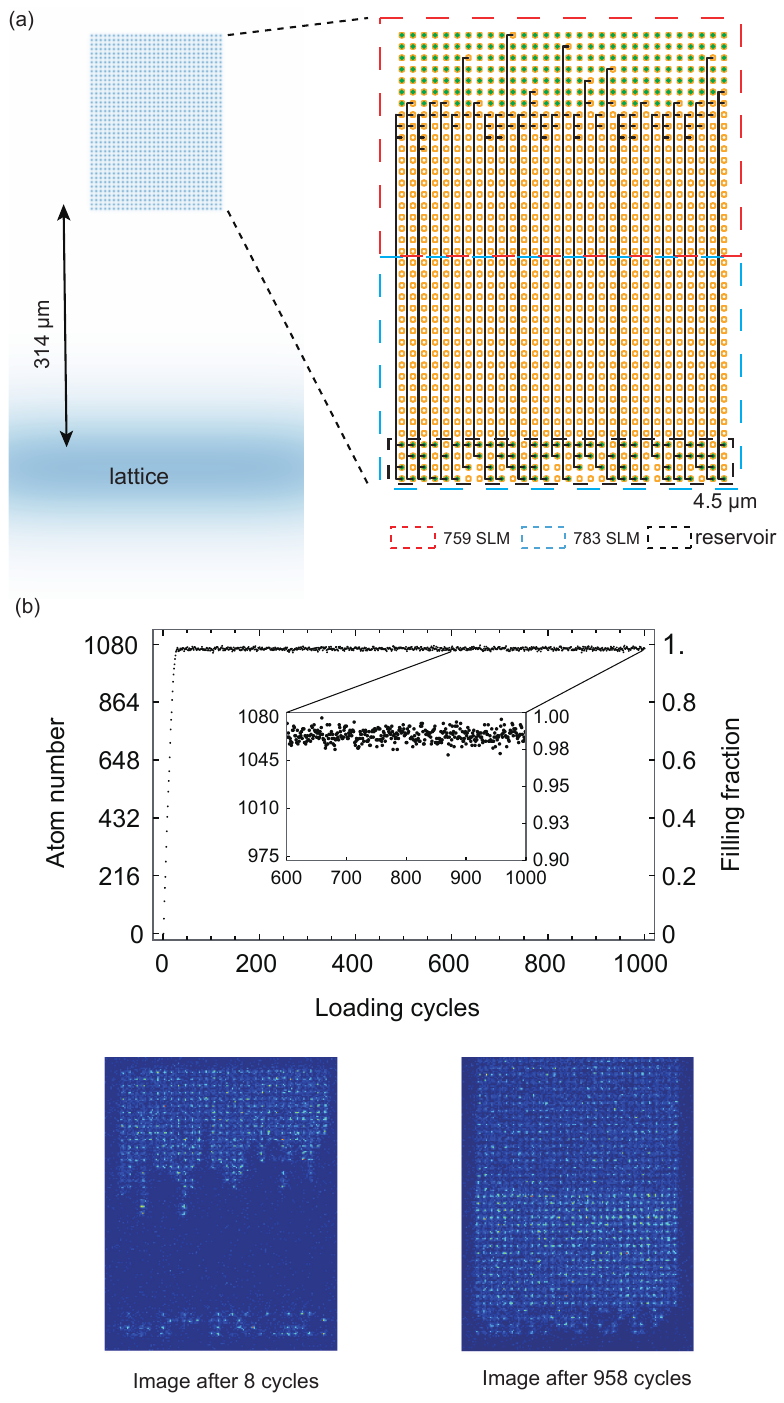}\caption{(a) Illustration of the continuous loading process of the tweezer arrays. Atoms are loaded into the movable tweezer array from the transport lattice and transported upward by approximately 314 $\mu$m. They are then transferred into the reservoir region of the static tweezer array. After imaging, the atoms are rearranged to fill the static tweezer array formed by the 759-nm and 783-nm SLMs. The same imaging and gray molasses cooling light are used for both tweezer arrays. (b) The number of atoms and the filling fraction in the static tweezers as a function of loading cycles. Two images after 8 and 958 cycles are also shown. }
\label{figS1}%
\end{figure}

We generate static optical tweezer arrays using two spatial light modulators (SLMs) operating at 759 nm and 783 nm, respectively. The two laser beams are combined using a polarization beam splitter. The laser powers measured before the objective are approximately 4.6 W at 759 nm and 4.8 W at 783 nm. Each array consists of $30\times20$ tweezer sites, with a spacing of approximately 4.5 $\mu\mathrm{m}$ between neighboring sites. The 759-nm tweezers have radial and axial trap frequencies of approximately $2\pi\times55$ kHz and $2\pi\times11.5$ kHz, respectively, and a trap depth of approximately 250 $\mu\mathrm{K}$. The 783-nm tweezers have radial and axial trap frequencies of approximately $2\pi\times57.5$ kHz and $2\pi\times13.5$ kHz, respectively, and a trap depth of approximately 260 $\mu\mathrm{K}$.  The two arrays are combined to form a total of 1200 tweezer sites. The $30\times4$ static tweezers along the bottom edge of the array serve as the reservoir region.

We overlap the movable 759-nm tweezer array with the reservoir tweezers, and  then adiabatically switch off movable tweezers over 1 ms, transferring the atoms into the static reservoir tweezers. After the transfer, we apply gray molasses cooling for 10 ms, and then image the atoms in the static tweezer array using narrow-linewidth imaging to identify occupied and empty sites. We then switch on the movable tweezer array and transport atoms from the reservoir region to fill the empty sites in the static array. The static tweezer array is filled column by column, with empty sites in each column filled from top to bottom. During rearrangement, the movable tweezer array travels along dedicated transport pathways between the columns of static tweezers. We apply gray molasses cooling \cite{brown2019gray,jenkins2022ytterbium} during rearrangement to mitigate heating and thus suppress losses. The rearrangement process, including image transfer, atom identification, and atom rearrangement, takes approximately 90 ms.

The entire sequence, from MOT loading to tweezer rearrangement, is repeated to fill the large static tweezer array. Since MOT preparation and tweezer operations take place in two separate chambers, the two processes can proceed in parallel. For parallel operation, MOT loading is restarted when the movable tweezers begin collecting atoms from the transport optical lattice. The detailed experimental sequence is provided in the Appendix. Each cycle takes 246.6 ms in the current experiment. By repeating this cycle, we increase the filling fraction of the static tweezer array. After rearrangement, the atoms remaining in the reservoir region are removed by transferring them into the movable tweezers and transporting them outside the static tweezer region. After approximately 30 loading cycles, the static tweezer array is nearly fully filled. In principle, the static tweezer array can be maintained indefinitely. The filling fraction over the 1000 loading cycles is shown in Fig. 2b, with an average filling fraction of 98.4\% between cycles 100 and 1000. A video of continuous loading over 1000 loading cycles is given in the supplementary materials.

\begin{figure}[ptb]
\centering
\includegraphics[width=8cm]{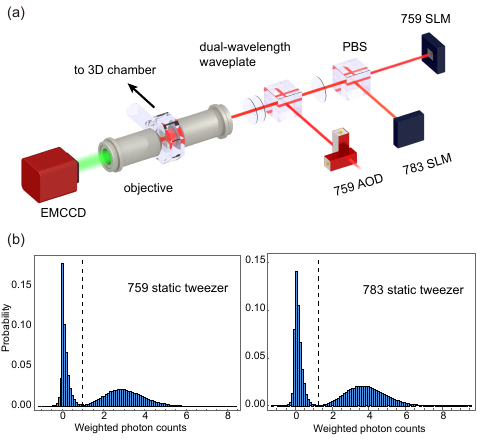}\caption{(a) The optical beam paths of the dual-wavelength magic-angle tweezer array. The vertically polarized tweezer light from the 783-nm SLM and the horizontally polarized light from the 759-nm SLM are combined using a PBS. A dual-wavelength waveplate, which acts as a $\lambda/2$ waveplate for 783-nm light and a $\lambda$ waveplate for 759-nm light, rotates the polarization of the 783-nm light from vertical to horizontal while leaving the polarization of the 759-nm light unchanged. A second PBS combines the vertically polarized light from the 759-nm AOD with the light from the SLMs. The polarizations of the 783-nm and 759-nm SLM beams are then independently rotated to their respective magic angles using the two subsequent dual-wavelength waveplates. (b) Histogram of the collected photons in the 759-nm and 783-nm static tweezer arrays for the same image light. }
\label{fig2}%
\end{figure}

Continuous loading of large optical tweezer arrays critically relies on high-fidelity, and low-loss fluorescence imaging. In our experiment, we use the narrow-linewidth  $^{1}S_{0}\rightarrow{^{3}P}_{1}, F=3/2$ transition to image atoms in the static tweezer arrays, and apply a magnetic field of about 22 G to resolve the Zeeman sublevels. A major challenge associated with narrow-linewidth imaging is that the ground and excited states generally have different optical polarizabilities in optical tweezers. The resulting differential light shift can significantly reduce the imaging fidelity. We mitigate this problem by exploiting the magic-angle condition, which is achieved by setting a specific angle between the linear polarization of the tweezer light and the magnetic field \cite{lis2023midcircuit}. At these angles, the transition frequency coincides with its free-space value and is, to first order, independent of the tweezer laser power.

Both the 759-nm and 783-nm tweezer wavelengths exhibit magic-angle conditions for the $^{1}S_{0}\rightarrow{^{3}P}_{1}, |F=3/2, m_F=-1/2\rangle$ transition. To determine the magic angles of the tweezer polarization, we measure the atomic transition frequencies both in the optical tweezers and in free space using an optical pumping spectroscopy technique.  The atoms are initially prepared in the $^{1}S_{0}, |F=1/2,m_F=1/2\rangle$ state. We then apply a $\sigma^{-}$-polarized laser pulse, tuned close to the $^{1}S_{0}, |1/2,1/2\rangle \rightarrow {^{3}P}_{1}, |3/2, -1/2\rangle$ transition, to optically pump the atoms into the $^{1}S_{0}, |1/2,-1/2\rangle$ state. The optical pumping pulse has a duration of 5 $\mu\mathrm{s}$. Subsequently, a resonant blast pulse addressing the $^{1}S_{0}, |1/2,1/2\rangle \rightarrow {^{3}P_{1}}, |3/2, 3/2\rangle$ transition is applied to remove the atoms that remain in the initial $|1/2,1/2\rangle$ state. We then image the remaining atoms. As the optical pumping frequency is scanned across the transition, the number of remaining atoms exhibits a peak at resonance. The free-space transition frequency is measured using the same procedure, except that the tweezer array is switched off during a 4-$\mu$s optical pumping pulse. We adjust the polarization of the tweezer light until the frequency shift of the atomic transition in the optical tweezers, relative to its free-space value, is smaller than the transition linewidth. The polarizations of the 759-nm and 783-nm tweezer beams are independently controlled using several dual-wavelength wave plates, which act as a half-wave plate at one wavelength and a full-wave plate at the other. The measured magic angles are approximately  $17^\circ$ for the 759-nm tweezer light and $34^\circ$ for the 783-nm tweezer light.

By independently setting the two tweezer polarizations to their respective magic angles, we achieve high-fidelity imaging of both static tweezer arrays using the same imaging light. We image the atoms along the radial direction using two imaging beams with $\pi$ and $\sigma^{-}$ polarizations, respectively. A two-photon detuning is introduced between the two beams to prevent the atoms from being optically pumped into dark states. The imaging pulse has a duration of 20 ms. Histograms of the collected photon counts in the 759-nm and 783-nm static tweezer arrays, obtained using the same imaging light pulse, are shown in Fig. 3. We characterize the imaging fidelity and atom survival probability by acquiring a few hundred pair of consecutive images (see details in Appendix). The measured imaging fidelities are 99.61(0.04)\% and 99.71(0.05)\%, while the corresponding atom survival probabilities are 99.3(0.1)\% and 99.4(0.1)\% for the 759-nm and 783-nm tweezer arrays, respectively.

Another important ingredient for continuous loading is the simultaneous application of gray molasses cooling to both tweezer arrays during atom rearrangement to suppress atom losses. We implement gray molasses cooling using two radial laser beams with $\pi$ and $\sigma^{+}$ polarizations and one axial laser beam with $\pi$ polarization. The cooling lights are blue-detuned by approximately 3 MHz from the $^{1}S_{0}\rightarrow{^{3}P_{1}}, |3/2, 1/2\rangle$ transition. At the respective magic angles, we find that the transition frequencies in the 759-nm and 783-nm tweezer arrays are similar, with a difference much smaller than the detuning of the gray molasses cooling light. This allows us to simultaneously apply gray molasses cooling to both tweezer arrays using the same cooling light.

An additional important requirement for continuous loading is to suppress the effects of the LAC pulses on atoms in the static tweezer arrays. We perform LAC using the $^{1}S_{0} \rightarrow {^{3}P}_{1}, |3/2, -1/2\rangle$ transition. To minimize the effect of the LAC pulses on the atoms in the static tweezers, we set the polarization angle of the movable tweezer light to $73^\circ$ relative to the magnetic-field direction. At this angle, the corresponding transition frequency in the movable tweezers is shifted by about 4.6 MHz from that in the static tweezers. This frequency separation is sufficient to suppress the disturbances to the previously loaded atoms.

\begin{figure}[ptb]
\centering
\includegraphics[width=8cm]{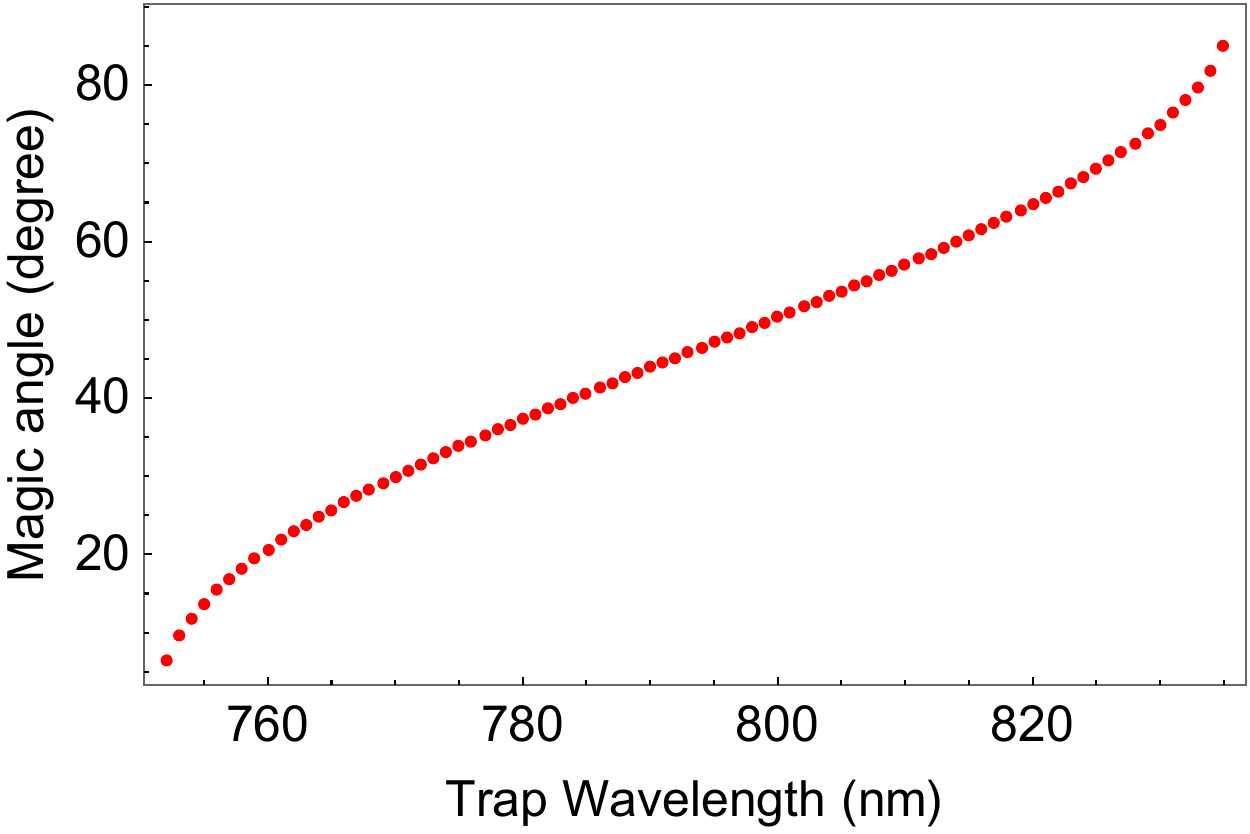}\caption{Calculated magic angles as a function of the tweezer wavelength. The parameters used in the calculations are a tweezer power of 4 mW, a radial waist of $0.52\lambda/\mathrm{NA}$ with NA=0.65,  and a magnetic field of 22 G.}
\label{figS1}%
\end{figure}

In conclusion, we have demonstrated continuous loading of a 1080-site optical tweezer array of $^{171}\mathrm{Yb}$ atoms. Our approach can be readily extended to larger arrays by combining multiple magic-angle tweezer arrays at different wavelengths. We calculate the magic angles for tweezer wavelengths ranging from 752 to 835 nm using the method described in Ref. \cite{norcia2018microscopic}. The results, obtained for a tweezer power of 4 mW, a radial waist of $0.52\lambda/\mathrm{NA}$ with $\mathrm{NA}=0.65$, and a magnetic field of 22 G, are shown in Fig. 4. Commercially available dichroic mirrors typically provide a wavelength separation resolution of approximately 4 nm. This allows the construction of tweezer arrays by combining 20 magic-angle tweezer arrays at different wavelengths. Further improvements in wavelength selectivity can be achieved using volume Bragg gratings, which allow the combination of different wavelength channels with a resolution of less than 1 nm. With this approach, tweezer arrays containing tens of thousands of $^{171}\mathrm{Yb}$ atoms can be achieved.

\begin{acknowledgments}
We thank J. Rui, J.-Y. Zhang, T. Xia, C.-Y. Lu, X.-C. Cheng, Y.-C. Duan, H.-W. Cheng, R. Lin, C.-R. Yi, Y. Li, Z.-Y. Wang, and J.-H. Zhang for helpful discussions. This work is supported by the Chinese Academy of Sciences (Grant No. XDB1690400), National Natural Science Foundation of China (under Grant No. 12325407, 12422409 and 12488301), the HFNL Self-Deployed Project (Grant Nos. ZB2024010401), and the Quantum Science and Technology-National Science and Technology Major Project (Grant No. 2021ZD0302101).
\end{acknowledgments}
Data availability: The data that support the findings of this article are openly available \cite{dataset}.

\section{Appendixes}

The experimental sequence for continuous loading is shown in Fig. 5. The propagation directions and polarizations of the LAC, imaging, gray molasses, and Raman beams, together with the corresponding energy-level diagrams, are shown in Fig. 6. Appendices A--D describe the technical details of the experiment. Appendix E presents the results obtained using the entire $30\times20$ 783-nm tweezer array as the reservoir to further increase the loading rate.

\section{Appendix A: MOT and transport lattice}

We use a 2D MOT to generate a cold atomic flux. The atoms are produced by heating an atomic oven to 340 degree. They are cooled in two dimensions using two retroreflected laser beams in the 2D MOT, which operates on the broad 399 nm $^{1}S_{0}\rightarrow{^{1}P}_{1}$ transition with a red detuning of 55 MHz. Each cooling beam has a power of approximately 100 mW and a diameter of 1.6 cm. A magnetic-field gradient of approximately 78 G/cm is provided by permanent magnets. A red-detuned push beam, with a detuning of 30 MHz, a power of 0.15 mW, and a diameter of 1.4 mm, pushes the atoms toward the 3D MOT chamber. The atoms travel approximately 30 cm from the 2D MOT to the center of the 3D MOT chamber.

\begin{figure*}[ptb]
\centering
\includegraphics[width=16cm]{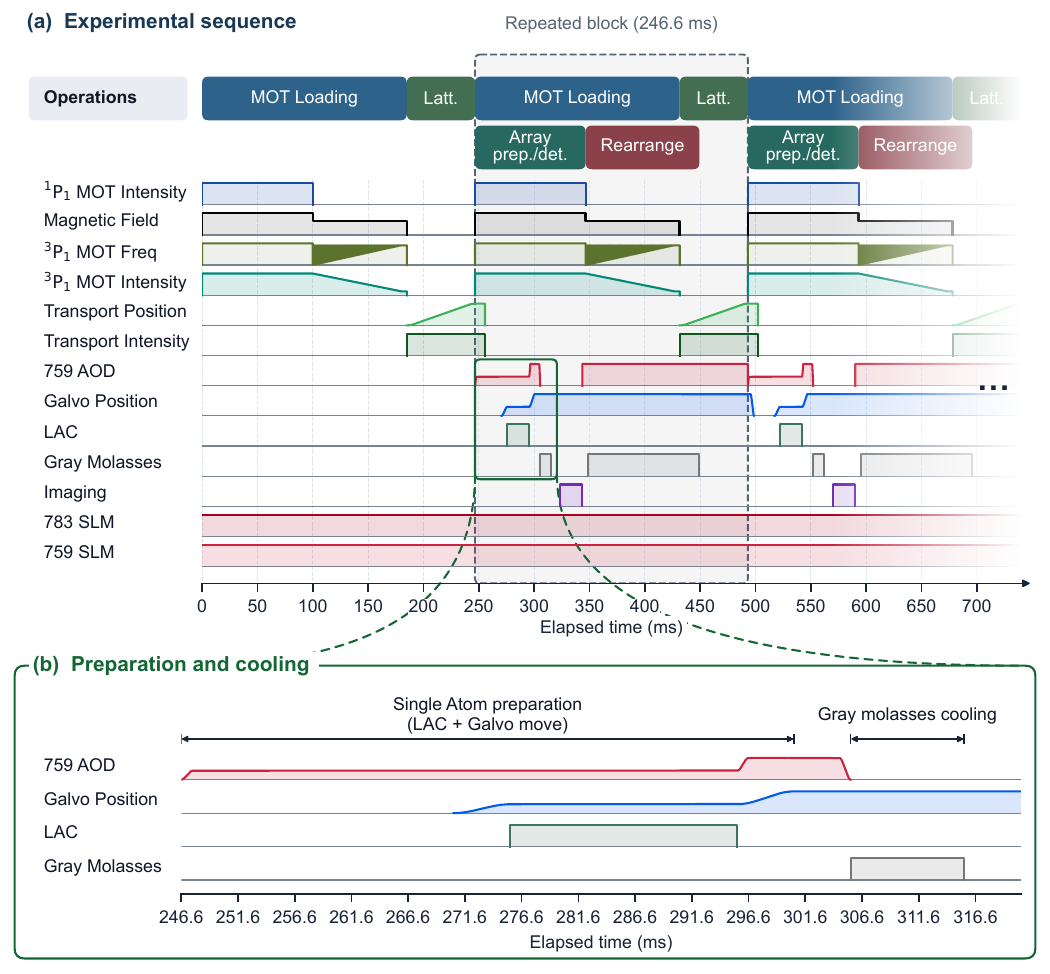}\caption{Experimental sequence for continuous loading of large-scale $^{171}\mathrm{Yb}$ arrays.}
\label{figS1}%
\end{figure*}

The atoms are captured and cooled by six cooling beams in the 3D MOT. The MOT beams have powers of approximately 16 mW in the horizontal direction and 6 mW in the vertical direction, with a beam diameter of 1 cm and a detuning of 40 MHz. The magnetic-field gradient of the 3D MOT is 14 G/cm along the direction of gravity. The atoms are subsequently transferred from the 399 nm MOT to a narrow-linewidth MOT operating on the 556 nm $^{1}S_{0}\rightarrow{^{3}P}_{1}$ transition. The frequency of the 556 nm laser is broadened by sweeping the radio frequency driving an AOM over a range of 9 MHz. During the compression stage, the laser power is reduced from 2 mW to 10 $\mu$W, and the frequency-sweep range is narrowed from 9 MHz to zero. The final laser frequency is red-detuned by approximately 200 kHz from resonance. The temperature of the atoms is about 13 $\mu$K.

The transport lattice is formed by two counterpropagating 556 nm laser beams derived from the same laser source. One beam has a waist of 200 $\mu$m and is focused approximately 5 cm from the center of the MOT chamber, while the other has a waist of 170 $\mu$m and is focused approximately 5 cm from the center of the glass cell. Both beams are red-detuned by 12 GHz from the the $^{1}S_{0}\rightarrow {^{3}P}_{1}, F=3/2$ transition. At a power of 0.4 W per beam, the transport lattice provides a trap depth of higher than approximately 140 $\mu$K. By ramping the frequency of one of the two beams, we transport the atoms from the 3D MOT chamber to the glass cell.

\section{Appendix B: Tweezer arrays}
The movable tweezer array is generated using a 759 nm laser with a maximum output power of 10 W. The AOD is driven by an arbitrary waveform generator card. The relative phases of the different frequency components are optimized to suppress interference between the tweezers. The static tweezer arrays are generated using two SLMs, illuminated by 783 nm and 759 nm lasers, each with a maximum output power of 20 W. The zeroth-order diffraction light is separated from the first-order diffraction light and blocked by a adjustable slit. The static tweezer patterns are generated using the weighted Gerchberg--Saxton (WGS) algorithm \cite{kim2019large}. Both the AOD-generated and SLM-generated tweezer arrays are homogenized using camera-based feedback.

\begin{figure*}[ptb]
\centering
\includegraphics[width=16cm]{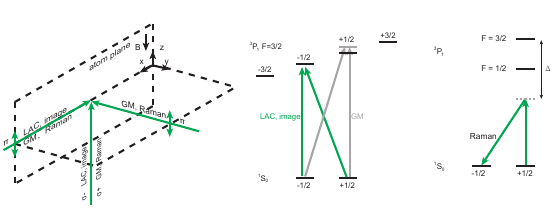}\caption{Directions and polarizations of LAC, image, gray molasses and Raman light, and the corresponding energy levels.}
\label{figS1}%
\end{figure*}

We use Raman spectroscopy to measure the tweezer trap frequencies. Two Raman laser beams, red-detuned by 12 GHz from the $^{1}S_{0}\rightarrow{^{3}P}_{1}, F=3/2$ transition, are applied to drive the Raman transition. The two beams have $\pi$ and $\sigma^{-}$ polarizations, respectively. To measure the radial trap frequency, both Raman beams are aligned along the radial direction. To measure the axial trap frequency, the $\pi$-polarized beam is aligned along the axial direction.

\section{Appendix C: Image fidelity and survival probability}

An electron-multiplying charge-coupled device (EMCCD) camera is used to collect fluorescence photons during imaging. We average over a few hundred images to obtain the point-spread function (PSF) for each tweezer site within the region of interest (ROI). The PSF is then used as a weighting function to process each fluorescence image, and the resulting weighted signal is used to determine whether each tweezer site is occupied or empty.

We acquire a few hundred pairs of consecutive images to characterize the detection infidelity and atom survival probability \cite{norcia2018microscopic}. Based on these images, we obtain four probabilities: $P_{11}$, the probability that both images indicate an occupied site; $P_{00}$, the probability that both images indicate an empty site; $P_{10}$, the probability that the first image indicates an occupied site while the second indicates an empty site; and $P_{01}$, the probability that the first image indicates an empty site while the second indicates an occupied site. The detection infidelity, which accounts for incorrectly identifying an empty site as occupied or an occupied site as empty, can be approximated by $P_{01}$. The detection threshold used to distinguish between empty and occupied sites is optimized to minimize the detection infidelity. The imaging fidelity is defined as $1-P_{01}$. The measured imaging fidelities are 99.61(0.04)\% and 99.71(0.05)\% for the 759-nm and 783-nm static tweezer arrays, respectively.

The atom survival probability is defined as the probability that an atom initially present in a tweezer survives the first imaging process and remains trapped until the second image is acquired. It can be estimated as
$P_s\approx 1-(P_{10}-P_{01})/P_1$
where $P_1=P_{10}+P_{11}$ is the probability of detecting an occupied site in the first image. The measured survival probability are 99.3(0.1)\% and 99.4(0.1)\% for the 759-nm and 783-nm static tweezer arrays, respectively.

\section{Appendix D: Rearrangement}

Once an image is acquired by the EMCCD camera, it is read out and transferred to a computer via a Camera Link interface. The computer then identifies the occupied and empty tweezer sites using the predetermined PSF templates and detection threshold. Based on the occupancy information, the computer determines the waveforms required for atom rearrangement. To reduce the computational overhead, a set of waveforms is precalculated and stored on the computer. The corresponding waveforms are retrieved according to the rearrangement requirements and sent to the AWG to control the AOD and rearrange the atoms.

During rearrangement, atoms are first loaded from the static tweezers into the movable tweezers by ramping up the power of the movable-tweezer laser over 300 $\mu$s. The movable tweezers are then displaced by approximately 2.25 $\mu$m along the row direction, from the static array to the rearrangement pathway, over 250 $\mu$s. They are subsequently moved vertically to the target row over 400 $\mu$s, followed by horizontal transport to the target column over 250 $\mu$s. Finally, the atoms are transferred into the target static tweezers by ramping down the movable-tweezer laser power over 300 $\mu$s. All atoms in the same column of the reservoir tweezers are rearranged simultaneously.

\section{Appendix E: Increase loading rate}

In the main text, we use a $30\times4$ tweezer array as the reservoir, allowing approximately 50 atoms to be added to the static tweezer array per cycle. This corresponds to a loading rate of approximately 185 atoms per second. The loading rate can be increased by using a larger reservoir. When the entire $30\times20$ 783-nm tweezer array is used as the reservoir, approximately 200 atoms can be added per cycle, corresponding to a loading rate of approximately 740 atoms per second. Fig. 7 shows the continuous loading of a $30\times20$ 759-nm tweezer array using the entire $30\times20$ 783-nm tweezer array as the reservoir.

\begin{figure}[ptb]
\centering
\includegraphics[width=8cm]{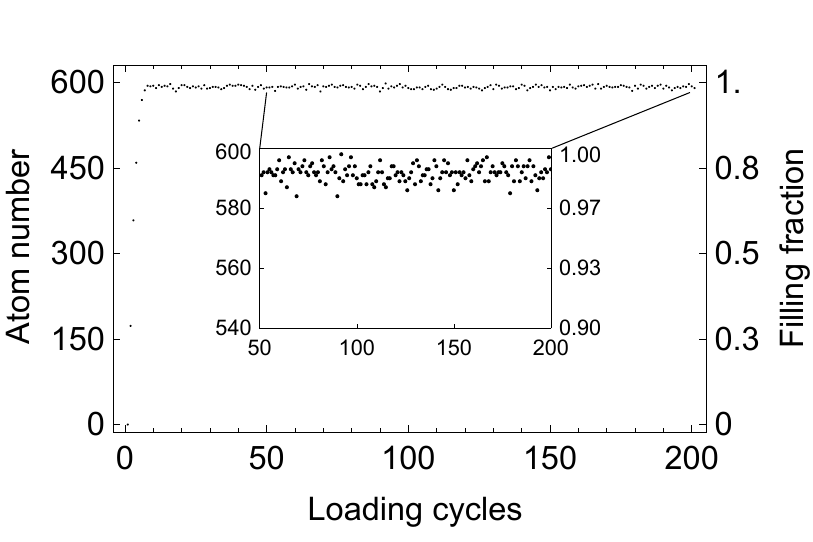}\caption{The number of atoms and filling fraction versus the number of loading cycles at a higher loading rate.}
\label{figS1}%
\end{figure}

\end{document}